\documentclass[conference]{IEEEtran}
\IEEEoverridecommandlockouts

\usepackage{cite}
\usepackage{amsmath,amssymb,amsfonts}
\usepackage{algorithmic}
\usepackage{graphicx}
\usepackage{textcomp}
\usepackage{url}
\usepackage{booktabs}
\usepackage{tabularx}
\usepackage[hidelinks]{hyperref}

\usepackage[table,dvipsnames]{xcolor}
\usepackage{comment}

\definecolor{colorrq}{HTML}{57cc99}
\definecolor{color-imp}{HTML}{4361EE}
\definecolor{hl_color_green}{HTML}{C2F0C2}

\usepackage{framed}
\newenvironment{coloredbox}[2]{%
  \setlength{\FrameSep}{5pt}%
  \colorlet{IntroBg}{#2}%
  \def\FrameCommand{%
    {\color{#1}\vrule width 5pt}%
    {\color{#2}\vrule width 5pt}%
    \colorbox{IntroBg}%
  }%
  \MakeFramed{\advance\hsize-\width \FrameRestore}%
  \vspace{6pt}
  \noindent\ignorespaces
}{%
  \vspace{6pt}
  \endMakeFramed
}

\newcommand{\cccse}{C3SE} 

\newcommand{\emphtable}[1]{\colorbox{hl_color_green}{\ensuremath{#1}}}

\def\BibTeX{{\rm B\kern-.05em{\sc i\kern-.025em b}\kern-.08em
    T\kern-.1667em\lower.7ex\hbox{E}\kern-.125emX}}

\begin{document}

\title{Cost-Effective Maintenance of Requirements-Test Alignment via Quantized LLMs}

\author{
\IEEEauthorblockN{Erik Lindstrand$^*$, Michal Spano$^*$, Mariia Zabolotnia$^*$, Francisco Gomes de Oliveira Neto}
\IEEEauthorblockA{Department of Computer Science and Engineering}
Chalmers University of Technology and the University of Gothenburg\\
Gothenburg, Sweden\\
\{guslinerbv, gusspanomi, guszabma\}@student.gu.se, francisco.gomes@cse.gu.se\\
\IEEEauthorblockA{$^*$These authors contributed equally to this work.}
}

\maketitle

\begin{abstract}

Large Language Models (LLMs) have recently shown promise for automating requirements–test (RT) trace generation, a task that supports software maintenance and evolution by maintaining alignment between requirements and testing artifacts. However, the computational cost of deploying full-precision LLMs can limit their practical use in development environments. In this paper, we investigate whether quantized LLMs, which use lower-precision weights to reduce memory and computational requirements and enable deployment on consumer-grade desktop hardware, can provide a more efficient alternative while preserving trace generation efficacy. Using the open-weight Mistral-7B model, 
we compare three quantization techniques (AWQ, GPTQ, and AQLM) against the full-precision model using sampled subsets from four RT datasets containing 433 requirements and 408 test cases obtained from industrial and public artifacts. Our results show that GPTQ and AWQ maintain efficacy comparable to the full-precision model while reducing GPU memory usage by more than half, making LLM-assisted traceability more feasible in practice. However, inference time does not necessarily decrease and artifact size and quality remain a key factor affecting scalability. Overall, our findings suggest that quantized LLMs provide a promising approach for supporting RT traceability in software maintenance workflows while significantly lowering hardware requirements.
\end{abstract}


\section{Introduction}
\label{sec:intro}

The increasing complexity of modern software systems poses a variety of challenges. As software systems grow in size, so does the associated software and development artifacts. Maintaining the alignment of such artifacts during software development becomes increasingly difficult as scale grows. One solution is to create and manage trace links between different artifacts (e.g., code, requirements, tests, components, etc.) to understand and maintain their alignment~\cite{jaber2013Effect}. However, manual creation and management of such trace-links is costly, particularly for natural language artifacts where domain expertise is needed to infer connections between different parts of the software system.

Meanwhile, Large Language Models (LLMs) have been helpful in Software Engineering tasks involving natural language artifacts~\cite{naveed2024Comprehensive}; notably in requirements engineering \cite{arora2024Advancing} and software testing~\cite{dakhel2024Effective, wang2024Software}. Their natural language understanding and summarization abilities have also been useful to identify alignment between requirements and testing artifacts, henceforth referred to as RT alignment. Particularly, Ivarsson and Setterström have demonstrated that LLM-assisted trace link generation is feasible and yields satisfactory results \cite{ivarsson2023automated}. This idea is further supported by a study from Leon-Quinstedt et al., who developed the \verb|REST-at| tool for automated requirements and tests alignment employing LLMs~\cite{quinstedt2024Optimizing}.

Despite promising results, adopting LLM-based approaches for requirements–test alignment presents practical challenges~\cite{hassine2024recover,fuch2025enabling}. Running models locally requires substantial computational resources, with some approaches demanding up to 140 GB of VRAM~\cite{quinstedt2024Optimizing}. This creates a high barrier to entry and limits scalability as the number of artifacts grows.

Cloud-based proprietary models such as OpenAI’s GPT or Google’s Gemini can reduce infrastructure burden and offer scalable deployment~\cite{hassine2024recover}. However, outsourcing inference to external providers raises security and compliance concerns when handling sensitive requirements and test data~\cite{fuch2025enabling,quinstedt2024Optimizing}. Organizations must therefore balance infrastructure costs against data confidentiality risks, complicating the practical adoption of LLMs for maintaining requirements–test alignment.

Here, we propose \textit{quantization} as a candidate solution to address the current obstacles hindering effective and affordable LLM-driven solutions for RT alignment~\cite{bai2024beyond}. Quantization is a term used for a group of techniques that aim to reduce the memory usage of ML (Machine Learning) models for cost-effective resource utilization. However, a notable side effect of quantization is the associated loss of precision in the model's parameters, which may lead to a degradation in performance.

Consequently, RT alignment has characteristics that make it a distinct context for studying quantization. The task relies on semantic understanding of natural language rather than syntactic code, making it sensitive to information loss in different ways. Moreover, industrial requirements are often confidential, making cloud deployment problematic and local quantized deployment particularly valuable. Finally, RT alignment is a maintenance task where artifact sets grow continuously, making scalability a relevant concern.

This paper investigates the trade-offs of using quantized LLMs to generate trace links between requirements and tests. We measure (i) \textbf{efficacy} to convey the quality of the produced results, and (ii) \textbf{efficiency} to quantify memory utilization and inference latency. We compare quantized models with the corresponding full-precision model, i.e., a non-quantized version of the model. Particularly, our research questions are:

\begin{coloredbox}{colorrq}{colorrq!20}
\textbf{RQ1}: Does quantization affect the \textbf{accuracy} of LLMs for generating RT trace links?\\

\noindent \textbf{RQ2}: Does quantization improve the \textbf{computational efficiency} of LLMs for generating RT trace links?\\

\noindent \textbf{RQ3}: How does the size of input artifacts impact the inference time and key efficacy metrics of LLMs in generating RT trace links?
\end{coloredbox}

To answer the RQs, we conduct an experiment comparing trace links generated by quantized and non-quantized LLMs against a ground truth from our industry partners mapping actual requirements and test cases. We evaluate effectiveness using balanced accuracy, precision, recall, and $F_1$-score (RQ1), and computational efficiency (RQ2) using inference time and GPU memory usage (VRAM). To assess scalability (RQ3), we vary the size of the requirements–test artifact set and analyze how performance and resource consumption evolve. The best-performing quantized model is compared directly to its non-quantized counterpart to determine whether efficiency gains are maintained as the artifact set grows. We extend the existing \verb|REST-at| tool~\cite{quinstedt2024Optimizing} to support quantized models and execute all experiments on a national academic infrastructure for scientific computing (\cccse)\footnote{\url{http://c3se.chalmers.se/}}, using publicly available models from HuggingFace\footnote{\url{https://huggingface.co/}}.

Our results indicate that some quantized models, specifically GPTQ and AWQ, occasionally match or even exceed the efficacy of the full-precision model in our study.\footnote{Our evaluation was conducted between May and July 2025. Although the evaluation is based on previous model versions, our insights target principles and practices that remain relevant across future generations of models.} Quantized models reduce the computational demands in VRAM by over 50\% in all datasets we consider. We discuss the associated trade-off in instrumenting and using quantized versions of LLMs for REST initiatives. Our contributions are:

\begin{itemize}
    \item Empirical evidence on the trade-offs of quantized LLMs for requirements–test (RT) alignment quantifying their impact on traceability accuracy and computational cost as the artifact set scales.

    \item Practical recommendations for adopting quantized LLMs in industrial traceability workflows.
    
    \item An extensible pipeline, including an updated integration of the REST-at traceability tool with support for quantized models, along with reusable scripts and datasets to enable replication and future comparative studies.\footnote{\url{https://github.com/Q-REST-at/Q-REST-at}}
\end{itemize}

\section{Background and Related Work}
\label{sec:background} 

Achieving requirements and test (RT) alignment involves activities that coordinate Requirements Engineering and Software Testing efforts in order to optimize product development~\cite{karhaapa2017What,unterkalmsteiner2014Taxonomy,barmi2011Alignment}. Traceability helps alignment by creating connections, i.e., trace links, that help to evaluate and improve requirements coverage \cite{bjarnason2014Challenges}. Previous research reveals that introducing tracing between requirements and test cases is costly, meanwhile, a lack of traceability also comes with significant additional cost. Contrastingly, a lack of traceability also comes with significant additional cost in updating and maintaining traces between evolving requirements and testing, particularly, in an evolving software system~\cite{bjarnason2014Challenges,gomes2017Challenges}.

Recent work has demonstrated the potential of large language models (LLMs) for automating requirements–test (RT) alignment. Ivarsson and Setterström reported that GPT-3.5-turbo achieved an average of 86.4\% across accuracy and recall, although precision remained lower at 45.5\%, indicating false positives in generated trace links~\cite{ivarsson2023automated}. In turn, Leon-Quinstedt developed a traceability tool named REST-at that support multiple proprietary and open-weight LLMs. REST-at showed that smaller models can achieve performance comparable to substantially larger ones. For example, LLaMA 3 (70B parameters) reached 100\% recall on an industrial dataset, compared to 90.8\% recall for GPT-3.5 (175B parameters)~\cite{quinstedt2024Optimizing}. Together, these studies suggest that LLMs can achieve strong recall and competitive overall accuracy in RT alignment.

However, both studies reported rapidly increasing computational demands as artifact sets grew. Moreover, computational cost increased nonlinearly, leading to longer inference times and higher financial cost. Running competitive local models required substantial hardware resources such as high-performance cloud infrastructure. When proprietary APIs were used instead, scalability improved but introduced governance and data confidentiality concerns~\cite{quinstedt2024Optimizing,fuch2025enabling}. These limitations highlight the need for approaches that reduce resource consumption while preserving traceability performance, motivating the exploration of LLM quantization to enable local deployment with minimal performance loss.

\subsection{Quantization of LLMs}

Quantization is one of the LLM compression techniques, along with pruning, knowledge distillation, and low-rank approximation\cite{bai2024beyond}. Quantization stands out because it directly reduces memory usage while maintaining reasonable accuracy and performance of LLMs with a notable acceleration of the inference latency~\cite{shen2024exploring}. Quantization converts the weights and activations from a high-precision data representation to a reduced-precision format~\cite{zhao2025benchmarking, bai2024beyond}. For instance, we can transform a single precision floating point (\verb|FP32|, with 32 bits) to an integer (\verb|INT8|, with 8 bits), which is particularly impactful at the scale of billions of parameters, enabling smaller-size model execution on resource-constrained devices.

Quantization can be applied during (i) training (Quantization-Aware Training, QAT) or (ii) post-training quantization (PTQ). QAT yields higher gains but is impractical, whereas PTQ is more feasible but may degrade performance~\cite{chen2024EfficientQAT,shen2024exploring}. Key quantization methods include:

\begin{itemize}
\item \textbf{Generative Pre-trained Transformers Quantization} (\textbf{GPTQ}) compresses only the model weights and reduces performance loss by optimally rounding them to lower precision. It is almost twice as effective as its predecessor (PTO) and can quantize a 175 billion parameter model in a few hours with minimal accuracy loss~\cite{frantar2023GPTQ}. 

\item \textbf{Activation-aware Weight Quantization} (\textbf{AWQ}) assumes that some weights are more important than others. By protecting the most significant activation outliers and more aggressively quantizing the rest, it helps maintain model accuracy. It shows nearly 3 times faster inference speed on a desktop, even allowing deployment and execution of a 13-billion model on a laptop with 8GB of RAM, which is of high interest for our study~\cite{lin2024AWQ}.

\item \textbf{Additive Quantization of Language Models} (\textbf{AQLM}) uses extremely low-bit compression settings (as low as 2 bits per parameter). Although AQLM is computationally expensive, the authors provide efficient CPU and GPU implementations specifically designed for token generation tasks that results in high accuracy~\cite{egiazarian2024AQLM}.

\item \textbf{SmoothQuant} supports quantization of both weights and activations by mitigating the impact of extreme activation values~\cite{xiao2023SmoothQuant}. Furthermore, low-precision fine-tuning methods such as QLoRA~\cite{dettmers2023qlora} reduce GPU memory usage while maintaining competitive performance.
\end{itemize}

Previous work has explored the trade-off of using quantized LLMs in software engineering. Afrin et al. apply AWQ to code-specialized models (CodeLlama, DeepSeekCoder) for code generation, measuring correctness and code quality~\cite{afrin2025quantization}. Their findings indicate that quantization can be applied to code models without significant degradation in the quality of the generated code such as readability and reliability. 

Our study uses publicly available models from HuggingFace that have been quantized using GPTQ, AWQ, and AQLM. These methods reduce the models' bit width, thereby lowering memory requirements and hardware demands. Particularly, our work differs from literature in two ways. First, RT alignment is a task that requires semantic matching of natural language artifacts under severe class imbalance (as low as 4\% positive links), a fundamentally different challenge from syntactic code correctness. Second, in addition to analyzing the degradation in performance, we investigate the impact of quantization in efficiency measures such as inference time or scalability with input size.
\section{Evaluation}
\label{sec:method}

We answer our research questions through an experiment that compares different techniques for generating trace links between requirements and test artifacts with respect to their trade-offs in efficacy and efficiency. We investigate one factor, which is the LLM used to generate the trace links. The factor is composed of four different levels: the full-precision (i.e., non-quantized) LLM and its different quantized versions (AWQ, GPTQ and AQLM). To minimize the complexity of our analysis as well as the execution costs, we choose only one LLM to compare the quantization techniques. Therefore, our experimental design is one-factor with several levels.

We select \texttt{Mistral-7B-Instruct-v0.2} as the fixed full-precision model in our experiments. This choice is motivated by its adoption in both research and industry, as well as its open-weight availability, which ensures accessibility and transparency compared to proprietary alternatives (e.g., ChatGPT, Claude Sonnet). Proprietary models typically do not disclose their internal architecture and often incur substantial usage costs, limiting their suitability for controlled experimentation. Table~\ref{tab:models} summarizes the models' configurations.

\begin{table}[h]
    \centering
    \footnotesize
    \caption{Mistral-based model specifications. The Bit column refer to the bit width used in the quantization.}
    \begin{tabularx}{\linewidth}{lllllX}
    \toprule
    \textbf{Model} & \textbf{Param} & \textbf{Bit} & \textbf{Group} &\textbf{Quantiz.} & \textbf{Tensor} \\
     & \textbf{Count} & & \textbf{Size} &\textbf{Scheme} & \textbf{Type} \\
    \midrule
    \href{https://huggingface.co/mistralai/Mistral-7B-Instruct-v0.2}{\textit{None}} & 7.24B & ---    & ---  & --- & BF16 \\
    \href{https://huggingface.co/TheBloke/Mistral-7B-Instruct-v0.2-AWQ}{AWQ}  & 1.2B  & 4 & 128 & Activation-aware & I32, FP16 \\
    \href{https://huggingface.co/TheBloke/Mistral-7B-Instruct-v0.2-GPTQ}{GPTQ} & 1.2B  & 4 & 128 & Hessian-based & I32, BF16, FP16 \\
    \href{https://huggingface.co/ISTA-DASLab/Mistral-7B-Instruct-v0.2-AQLM-2Bit-2x8}{AQLM} & 2.01B & 2 & --- & 2$\times$8-bit Codebooks & FP16, I8 \\
    \bottomrule
    \end{tabularx}
    \label{tab:models}
\end{table}


\subsection{Instrumentation and Data Collection}

\begin{figure}
    \centering
    \includegraphics[width=\linewidth]{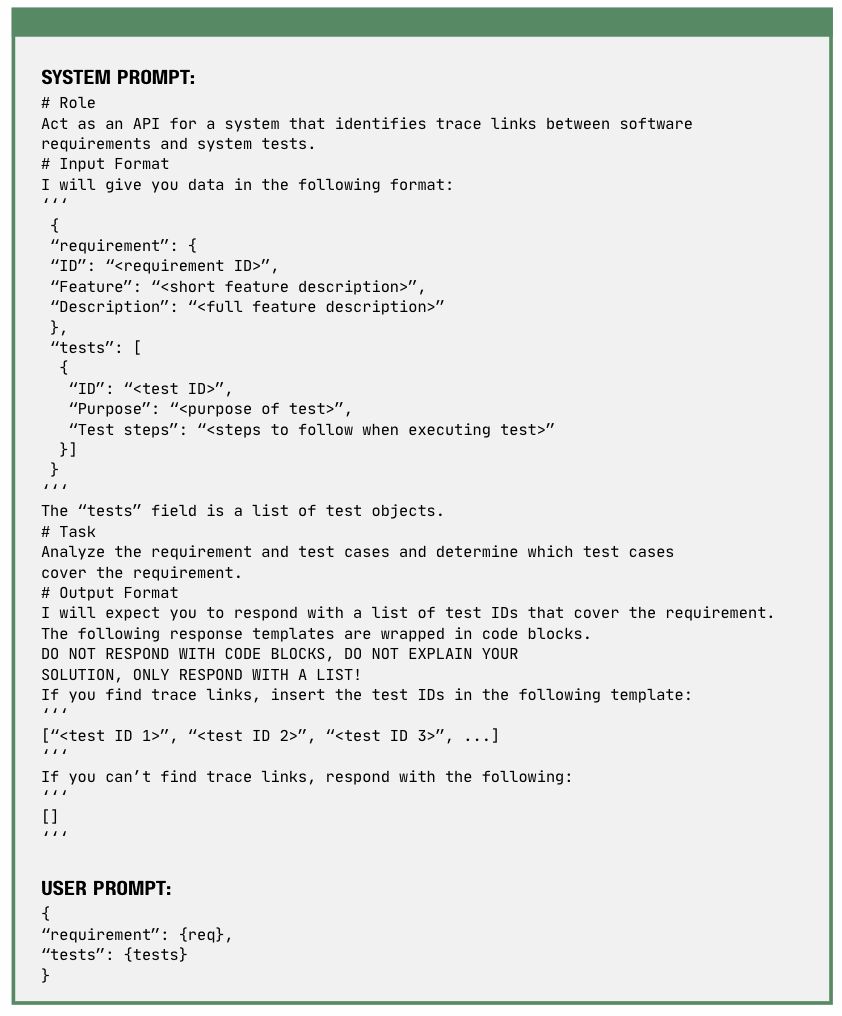}
    \caption{System and user prompt templates.}
    \label{fig:system_prompt}
\end{figure}

To enable comparison with prior work, we build on the experimental setup proposed by Leon-Quinstedt et al.~\cite{quinstedt2024Optimizing}. We selected this study because its tool (REST-at) and datasets, which contain industry requirements and test artifacts, are publicly available.\footnote{\url{https://github.com/BaoLindgren/REST-at/}}. We reuse two datasets of requirements and test artifacts as ground truth, as well as the prompt template (Figure~\ref{fig:system_prompt}) for generating trace links~\cite{quinstedt2024Optimizing}. Model hyper-parameters are kept constant across different models (quantized and non-quantized). We set $\text{temperature} = 0.1$ to minimize the variations of the LLMs' output.

We extend \texttt{REST-at} by adding support for (i) quantized models, and (ii) logging efficiency benchmark data from the models' execution. We run our experiment on \cccse, a cloud platform for scientific computing. \cccse~is built around NVIDIA GPUs, and allows executing jobs on demand. Therefore, we execute the experiment on dedicated NVIDIA A100 Tensor Core GPUs\footnote{\url{https://www.nvidia.com/en-us/data-center/a100/}}. All gathered performance and efficiency metrics are thus based on this hardware configuration.

In total, we evaluate our approach on four datasets. Two datasets originate from Leon-Quinstedt et al.: \textbf{AMINA}, collected from an energy company, and \textbf{BTHS}, derived from the Bluetooth Headset Profile 1.2 specification.\footnote{\url{https://www.bluetooth.com/specifications/specs/headset-profile-1-2/}} We further include \textbf{HealthWatcher} (HW), a public health system dataset previously used in traceability research,\footnote{\url{https://zenodo.org/records/8081523}} and \textbf{Mozilla}, a web-scraped repository of browser requirements and test cases collected for this study.\footnote{\url{https://www-archive.mozilla.org/quality/browser/front-end/testcases/}}

In all datasets, a requirement is a feature name and its description, while a test case includes a purpose and the corresponding test steps. Both test and requirements are written using natural language. Table~\ref{tab:rt-example} presents an example of a requirement and test from the BTHS dataset.

\begin{table}
    \centering
    \footnotesize
    \caption{Example of a requirement (Req) and a linked test case (TC) from the BTHS and HealthWatcher dataset. The artifacts include title, and then content (e.g., description, conditions, steps, etc.).}
    \label{tab:rt-example}

    \begin{tabularx}{\linewidth}{lX}
    \toprule
    \multicolumn{2}{l}{\textbf{BTHS:}} \\
    \textbf{Req:} & 4.6.1 "Audio Connection Transfer from AG to HS","The audio connection transfer from AG to HS is initiated by a user action on the HS side. To effect this transfer, the HS shall send the AT+CKPD=200 command to the AG."
    \\
    \textbf{TC:} & "To verify that the AG can perform an audio connection transfer from AG to HS initiated by a user action on the headset."\\
    & "Initial condition: - Both devices are initilized. Ensure HS and AG are ..." \\
    & " Expected Outcome AG: The user action on the HS transfers the audio connection from AG to HS"\\
    \midrule
    \multicolumn{2}{l}{\textbf{HealthWatcher:}}\\
    \textbf{RE:} & "Update health unit","This use case allows the health unit's data to be updated."
    \\
    \textbf{ST:} & "1. The employee chooses the update health unit option." \\
    & "2. The system retrieves the list of all health units."\\
    & "3. The list of health units is returned to the employee." \\
    & $\cdots$ \\
    & "14.The system stores the updated health unit information."\\
    \bottomrule
    \end{tabularx}
\end{table}

In turn, Table~\ref{tab:char-distribution} presents information about the dataset, such as the number of requirements or test cases. For brevity, we share further details about the dataset in our replication package. This includes the number of trace links in the datasets, as well as the different types of links (e.g., one-to-many or many-to-many). To prevent the model from relying on artifact identifiers when generating trace links, we removed all requirement and test IDs before providing the artifacts to the model.

\begin{table}[h]
    \centering
    \footnotesize
    \caption{Full dataset character distribution.}
    \label{tab:char-distribution}
    \begin{tabular}{lllcccc}
    \toprule
    \textbf{Dataset} & \textbf{Reqs} & \textbf{Tests} & \textbf{Feature} & \textbf{Description} & \textbf{Test steps}\\
    \midrule
    AMINA         & 100 & 130 & 27.5 & 153.32 & 172 \\
    BTHS          & 8 & 15    & 33.7 & 487.50 & 677 \\
    Mozilla       & 316 & 254 & 18.9 & 81.41  & 663 \\
    HealthWatcher & 9 & 9     & 16.8 & 177.44 & 996 \\
    \bottomrule
    \end{tabular}
\end{table}

Running the experiment on the full set of requirements is infeasible due to the computational cost of LLM inference and limited cloud resources shared across the university. We therefore sample from the two largest datasets (AMINA and Mozilla), while the smaller datasets (BTHS and HealthWatcher) are used in full.

For each run, we perform stratified random sampling of 25 requirements to preserve diverse trace link structures. Stratification is based on link types, including one-to-one ($1{:}1$), one-to-many ($1{:}M$), many-to-one ($M{:}1$), and many-to-many ($N{:}M$). The replication package documents the distribution of link types in each sampled subset, as well as the number of tests not mapped to any requirement. Table~\ref{tab:dataset-exec} shows the different characteristics of the artifact subsets used in the execution of the experiment.

\begin{table}
  \centering
  \caption{Dataset specification used in the experiment execution, including the distribution of trace link types and the prevalence (Prev.) of positive links, and unassigned links (Unass.). For Mozilla and AMINA, we randomly chose one out of the 10 random subsets used in our experiment.}
  \label{tab:dataset-exec}
  \begin{tabular}{lrrrrr}
  \toprule
  \textbf{Dataset} & \textbf{Req} & \textbf{ST} & \textbf{Pos.} & \textbf{Neg.} & \textbf{Prevalence} ($\%$)\\
    \midrule
  BTHS           &  8    & 15  & 20 & 100 & 16.67 \\
  HealthWatcher  &  9    &  9  &  9 &  72 & 11.11 \\
  AMINA          & 25    & 38  & 39 & 911 &  4.11 \\
  Mozilla        & 25    & 18  & 18 & 432 &  4.00 \\
  & \\
  \toprule
  \textbf{Dataset} & $1{:}1$ & $1{:}M$ & $M{:}1$ & $N{:}M$ & \textbf{Unassigned}\\
  \midrule
  BTHS           &   1:1 & 3:8 & 0:0 & 3:6 & 1  \\
  HealthWatcher  &   9:9 & 0:0 & 0:0 & 0:0 & 0  \\
  AMINA          & 19:19 & 4:17 & 1:1 & 1:2 & 0 \\
  Mozilla        & 18:18 & 0:0 & 0:0 & 0:0 & 7  \\  
  \bottomrule
  \end{tabular}
\end{table}

\subsection{Data Analysis}

\begin{figure}
    \centering
    \includegraphics[width=\linewidth]{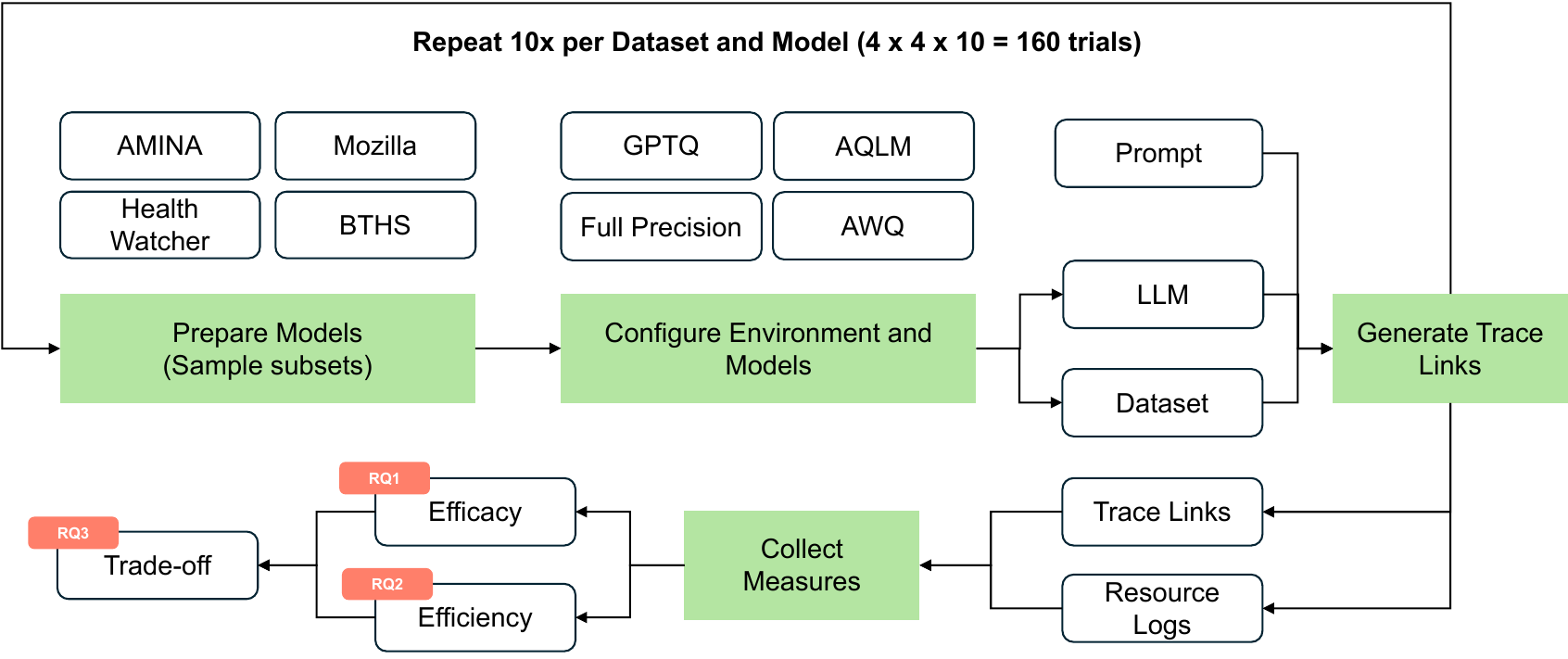}
    \caption{Overview of our experimental study.}
    \label{fig:exp-overview}
\end{figure}

The dependent variables used to analyze cost-effectiveness are balanced accuracy, precision, recall, and $F_1$-score (RQ1: efficacy), as well as inference time and GPU memory-usage (RQ2: efficiency). To answer RQ3, we analyze the trade-off between the efficacy and efficiency results. Figure~\ref{fig:exp-overview} provides an overview of the different steps in our experiment.

Table~\ref{tab:rq1-metrics} illustrates how generated trace links are categorized as true positives, false positives, true negatives, and false negatives for the purpose of computing the \textbf{efficacy} metrics.

\begin{table}
    \centering
    \footnotesize
    \caption{Efficacy metrics for evaluating RT alignment based on the presence (positives, $P$) or absence (negatives, $N$) of trace links. We classify predictions into true positives (TP), true negatives (TN), false positives (FP), and false negatives (FN).}
    \label{tab:rq1-metrics}
    \begin{tabularx}{\linewidth}{ll}
    \toprule
    \textbf{Metric} & \textbf{Definition} \\
    \midrule
    Positive ($P$) & A trace link between a requirement and a test.\\
    Negative ($N$) & An absence of a trace link between a req. and a test.\\
    $TP$: & A correctly detected existing trace link. \\
    $TN$: & A correct omission of a trace link which should not exist. \\
    $FP$: & A detection of a trace link which should not exist. \\
    $FN$: & An incorrect omission of a trace link which should exist.\\
    \midrule
    Prevalence & $P / (P + N)$ \\
    Accuracy & $(TP + TN) / (P + N)$ \\
    Precision & $TP / PP$ \\
    Recall & $TP / P$ \\
    $F_1$-score & The harmonic mean of precision and recall.\\
    \bottomrule
    \end{tabularx}
\end{table}

In our datasets, the number of true negatives ($TN$) greatly exceeds the number of true positives ($TP$). This imbalance is expected in RT traceability, since the confusion matrix considers all possible requirement–test pairs while only a small subset corresponds to valid links~\cite{quinstedt2024Optimizing}. Consequently, a model could achieve a high conventional accuracy score by predicting only negative labels (i.e., no trace links). To account for this imbalance, we report the \textit{balanced accuracy}, which averages the accuracy of the positive and negative classes and therefore provides a more reliable measure for our setting. Balanced accuracy is defined as the mean of the true positive rate and true negative rate:

\[
\text{Balanced accuracy} = \cfrac{1}{2}\Big(\cfrac{TP}{TP + FN} + \cfrac{TN}{TN + FP}\Big)
\]

To evaluate \textbf{efficiency}, we measure inference time for the trace generation step and the maximum allocated GPU memory (VRAM) during each run. We report the mean and standard deviation of these metrics across 10 repeated executions of each treatment.

We perform statistical analysis to detect statistically significant differences (SSD) between treatments. The collected data (Section~\ref{sec:results}) failed the Shapiro–Wilk normality test, indicating a non-normal distribution. Therefore, we apply non-parametric methods. Since observations are grouped by dataset and are not independent, we use the Friedman test as a non-parametric alternative to repeated-measures ANOVA~\cite{mccrum2008statisticalTests}.

When the Friedman test indicates significant differences, we conduct pairwise post-hoc comparisons using the paired Wilcoxon signed-rank test. To control the family-wise error rate across multiple comparisons (i.e., alpha inflation), we apply the Holm–Bonferroni correction~\cite{abdi2010HolmBonferroni,deOliveiraNeto2019evolution}.

To quantify the magnitude of observed differences, we compute a paired version of Vargha and Delaney’s $\hat{A}_{12}$ (VDA) statistic~\cite{vargha2000Effect}. VDA estimates the probability that values from one treatment (A) tend to be larger than those from another (B) and is commonly used as a measure of effect size in non-parametric analyses~\cite{deOliveiraNeto2019evolution}. For instance, a VDA of 0.70 indicates that values from treatment A are larger than those from treatment B in 70\% of the paired comparisons, which is a large effect in favor of A. In contrast, a VDA of 0.5 would indicate 50\% chance of A outperforming B, suggesting a negligible effect. 

Note that for metrics where higher values indicate better performance (e.g., for RQ1 and Balanced Accuracy or $F_1$-score), a larger VDA suggests that treatment $A$ tends to outperform treatment $B$. Conversely, for metrics where lower values are preferable (e.g., for RQ2 and inference time or VRAM usage), a smaller VDA indicates better performance by treatment $A$. Following the guidelines of Vargha and Delaney~\cite{vargha2000Effect}, effect sizes are interpreted using the threshold values in Table~\ref{tab:vda-thresholds}.

\subsection{Data Availability}

Our replication package is available at: \url{https://github.com/Q-REST-at/Q-REST-at}. The repository contains the four datasets used in the study, the prompt templates, scripts for data processing and statistical analysis, and CSV files containing the measurements collected during trace link generation. These materials allow reproduction of the reported analyses and support further investigation of quantized LLMs for RT traceability.

The repository provides a snapshot reference that allows the same model versions to be retrieved from their original sources (assuming they remain available). The execution scripts, Docker containers, and configuration files used to run the experiments will be released after the blind review process is over.

\begin{table}
\centering
\caption{Interpretation of $A_{\text{paired}}$ effect sizes.}
\label{tab:vda-thresholds}
\begin{tabular}{ll}
\toprule
\textbf{Effect Size} & \textbf{Range of $A_{\text{paired}}$} \\
\midrule
Negligible           & \( 0.44 < A_{\text{paired}} < 0.56 \) \\
Small  & \( 0.56 \le A_{\text{paired}} \le 0.64 \) \text{ or } \( 0.34 < A_{\text{paired}} \le 0.44 \) \\
Medium & \( 0.64 \le A_{\text{paired}} < 0.71 \) \text{ or } \( 0.29 < A_{\text{paired}} \le 0.34 \) \\
Large  & \( A_{\text{paired}} \ge 0.71 \) \text{ or } \( A_{\text{paired}} < 0.29 \) \\
\bottomrule
\end{tabular}
\end{table}


\section{Results}
\label{sec:results}

Table~\ref{tab:results-all} summarizes the impact of the evaluated quantization techniques across all datasets. The first four columns correspond to RQ1 (efficacy), while the remaining columns address RQ2 (efficiency). Some treatments were excluded from the post-hoc statistical analysis due to zero or near-zero variance in the collected measurements, which makes pairwise comparisons unreliable. For example, AWQ and AQLM show zero variance across the efficacy metrics for the BTHS dataset. In addition, AQLM was not included in the RQ1 post-hoc comparisons because its efficacy scores were consistently very low (typically $\leq 0.5$), indicating limited practical relevance.

A similar situation occurs for the VRAM metric. For both the BTHS and HealthWatcher datasets, most treatments show almost no variance in VRAM usage, with AQLM being the only exception. Because this lack of variability prevents meaningful statistical comparisons, no post-hoc analysis was conducted for VRAM on these two datasets. Nonetheless, our scripts in the replication package can be used to generate the complete tables.

\begin{table*}
\centering
\caption{Results per dataset with mean and standard deviation. Time to analyzed is measured in seconds (s), and VRAM usage is reported in mebibytes (MiB), where $1\ \mathrm{MiB} = 2^{20}\ \mathrm{bytes}$}
\label{tab:results-all}
\begin{tabular}{lrrrrrr}
\toprule
\textbf{Model} & \textbf{Balanced Accuracy} & \textbf{Precision} & \textbf{Recall} & \textbf{$F_1$-score} & \textbf{Time to Analyze} & \textbf{VRAM Max Usage MiB} \\
\midrule

\textbf{AMINA:} \\
NONE & $0.88\pm0.07$ & $0.76\pm0.14$ & \emphtable{0.82\pm0.12} & $0.78\pm0.1$ & $139.36\pm250.53$ & $16962.0\pm2907.27$ \\
AWQ & $0.87\pm0.07$ & $0.75\pm0.14$ & $0.81\pm0.12$ & $0.76\pm0.07$ & $70.15\pm130.02$ & $5582.0\pm197.97$ \\
GPTQ & \emphtable{0.89\pm0.05} & \emphtable{0.78\pm0.1} & $0.82\pm0.13$ & \emphtable{0.79\pm0.09} & \emphtable{40.62\pm46.7} & $6533.4\pm196.61$ \\
AQLM & $0.52\pm0.06$ & $0.07\pm0.13$ & $0.01\pm0.02$ & $0.02\pm0.04$ & $646.32\pm464.42$ & \emphtable{4060.0\pm145.34} \\
\midrule

\textbf{BTHS:}\\
NONE & $0.74\pm0.0$ & $0.52\pm0.01$ & $0.84\pm0.03$ & $0.64\pm0.0$ & \emphtable{8.39\pm0.09} & $16327.0\pm0.0$ \\
AWQ & $0.77\pm0.0$ & $0.57\pm0.0$ & \emphtable{0.85\pm0.0} & \emphtable{0.68\pm0.0} & $13.7\pm0.27$ & $6089.0\pm0.0$ \\
GPTQ & \emphtable{0.78\pm0.02} & \emphtable{0.6\pm0.03} & $0.8\pm0.02$ & $0.68\pm0.02$ & $9.1\pm0.32$ & $7175.0\pm0.0$ \\
AQLM & $0.42\pm0.0$ & $0.0\pm0.0$ & $0.0\pm0.0$ & $0.0\pm0.0$ & $551.14\pm109.3$ & \emphtable{4766.6\pm58.66} \\

\midrule
\textbf{HealthWatcher:} \\
NONE & $0.6\pm0.01$ & $0.28\pm0.02$ & $0.39\pm0.06$ & $0.33\pm0.03$ & \emphtable{9.36\pm1.19} & $15531.0\pm0.0$ \\
AWQ & $0.61\pm0.0$ & $0.3\pm0.0$ & $0.33\pm0.0$ & $0.32\pm0.0$ & $22.88\pm0.58$ & $5519.0\pm0.0$ \\
GPTQ & \emphtable{0.64\pm0.01} & \emphtable{0.34\pm0.01} & \emphtable{0.56\pm0.0} & \emphtable{0.42\pm0.01} & $9.94\pm0.83$ & $6463.0\pm0.0$ \\
AQLM & $0.47\pm0.03$ & $0.04\pm0.07$ & $0.04\pm0.07$ & $0.04\pm0.07$ & $433.99\pm105.95$ & \emphtable{4087.4\pm84.8} \\
\midrule

\textbf{Mozilla:}\\
NONE & $0.92\pm0.06$ & $0.86\pm0.13$ & \emphtable{0.63\pm0.14} & \emphtable{0.71\pm0.11} & \emphtable{15.67\pm2.49} & $16128.4\pm145.76$ \\
AWQ & $0.92\pm0.06$ & $0.87\pm0.12$ & $0.55\pm0.16$ & $0.66\pm0.13$ & $19.6\pm2.54$ & $6146.0\pm203.28$ \\
GPTQ & \emphtable{0.93\pm0.06} & \emphtable{0.88\pm0.12} & $0.54\pm0.13$ & $0.66\pm0.12$ & $16.59\pm1.92$ & $7093.4\pm186.49$ \\
AQLM & $0.55\pm0.06$ & $0.13\pm0.12$ & $0.15\pm0.11$ & $0.13\pm0.11$ & $398.29\pm320.22$ & \emphtable{4504.0\pm148.14} \\
\bottomrule
\end{tabular}
\end{table*}

\subsection{RQ1 - Efficacy when Generating Trace Links}

Overall, the full-precision model achieves high recall and $F_1$-score, consistent with previous findings~\cite{quinstedt2024Optimizing}. However, it performs poorly on the HealthWatcher dataset (all efficacy metrics $\leq 0.5$). Because all treatments exhibit similarly low efficacy on this dataset, we exclude HealthWatcher from the remainder of the efficacy discussion. Moreover, note that the performance is mainly stable with little to no standard deviation. Particularly for BTHS, the lack of variance is not surprising. The dataset contains only 8 requirements and 15 tests, yielding 120 possible pairs. Given that we have low temperature setting (0.1), the model operates ``quite'' deterministically, producing nearly identical outputs across all runs. This is a predictable consequence of combining a tiny artifact space with a low-temperature setting.

Across the remaining datasets, the quantized models GPTQ and AWQ generally match, and in some cases slightly exceed, the performance of the full-precision model (NONE). For example, GPTQ achieves the highest $F_1$-score on AMINA ($\mu = 0.79$), while showing similar trends for precision and balanced accuracy. Note that GPTQ does not show notable degradation in efficacy on any dataset, suggesting that quantization can preserve trace generation performance.

In contrast, AQLM performs poorly across most efficacy metrics, rarely exceeding $0.1$ and frequently producing values close to zero (e.g., BTHS for precision, recall, and $F_1$-score). This behavior is related to the aggressive 2-bit quantization used by AQLM, which substantially reduces the information retained in the model and limits its ability to generate usable trace links.

To better understand these differences, we conducted pairwise post-hoc comparisons (Table~\ref{tab:rq1-posthoc}). For brevity, we report only results with statistically significant differences (SSD).\footnote{Comparisons involving AQLM consistently showed SSD; however, since all efficacy scores were very low, these comparisons were excluded from the table and subsequent discussion.}

\begin{table}
\centering
\caption{Results of the pairwise post-hoc test. For brevity, we present results with SSD ($p.adj \leq 0.05$). Treatments with better performance are marked in bold.}
\label{tab:rq1-posthoc}
\begin{tabular}{lllrrl}
    \toprule
    \textbf{Metric} & \textbf{Treat. A} & \textbf{Treat. B} & \textbf{$p$.adj} & \textbf{VDA} & \textbf{Magnitude}\\
    \midrule
    \textbf{BTHS:} \\    
    Bal. Acc.    & \textbf{GPTQ} & NONE & 0.01 & 0.95 & Large \\
    Precision    & \textbf{GPTQ} & NONE & 0.01 & 0.95 & Large \\    
    $F_1$-score  & \textbf{GPTQ} & NONE & 0.01 & 0.95 & Large \\
    \midrule
    \textbf{Mozilla:} \\
    Recall: & GPTQ & \textbf{NONE} & 0.04 & 0.15 & Large     \\
    Recall  & AWQ  & \textbf{NONE} & 0.04 & 0.15 & Large     \\
    $F_1$-score & GPTQ & \textbf{NONE} & 0.04 & 0.15 & Large \\    
    $F_1$-score & AWQ  & \textbf{NONE} & 0.04 & 0.20 & Large \\
    \bottomrule
\end{tabular}
\end{table}

Most pairwise comparisons did not reveal SSD. For instance, no significant differences were observed among treatments for the AMINA dataset. Only the Mozilla dataset shows statistically significant improvements for the full-precision model. Considering that each experimental run evaluates relatively small subsets of requirements (approximately 25 per run), these results suggest that quantized models provide efficacy comparable to full-precision models in practice.

\begin{coloredbox}{colorrq}{colorrq!20}
\textbf{Answer to RQ1:} Quantization does not substantially affect the efficacy of LLMs for generating RT trace links. The quantized models GPTQ and AWQ achieve performance comparable to the full-precision model across balanced accuracy, precision, recall, and $F_1$-score, with only minor differences observed in practice. In contrast, AQLM consistently yields very low efficacy scores, indicating that its aggressive 2-bit quantization is not suitable for generating RT trace links.
\end{coloredbox}

\subsection{RQ2 - Resource Efficiency}

As expected, quantization substantially reduces GPU memory consumption (Table~\ref{tab:results-all}). Across all datasets, AWQ and GPTQ require less than half the VRAM used by the full-precision model, while AQLM reduces memory usage to roughly one quarter due to its aggressive 2-bit quantization. In contrast, the full-precision model consistently shows the highest memory consumption, reaching up to 17,000\,MiB of VRAM. Our pairwise statistical tests confirm that these differences are large and statistically significant (Table~\ref{tab:rq2-posthoc}).

\begin{table}
    \centering
    \caption{Post-hoc analysis for resource efficiency for the Mozilla dataset. Results for AWQL were omitted because they were all statistically significant and with a large effect.}
    \label{tab:rq2-posthoc}
    \begin{tabular}{llrrrr}
        \toprule
         \textbf{Treat. A} & \textbf{Treat. B} & \textbf{$p$.adj} & \textbf{SSD} & \textbf{VDA} & \textbf{Magnitude}\\
        \midrule
        \textbf{Inference Time (s):} \\
         AWQ  & \textbf{GPTQ} & 0.01  & Yes & 1.00 & Large \\
         AWQ  & \textbf{NONE} & 0.01  & Yes & 1.00 & Large \\
         GPTQ & NONE & 0.06  &  No & ---  & --- \\
        \midrule
        \textbf{VRAM Usage:} \\
        \textbf{AWQ}  & NONE & 0.01 & Yes & 0.00 & Large \\
        \textbf{GPTQ} & NONE & 0.02 & Yes & 0.00 & Large \\
        \bottomrule
        \end{tabular}
\end{table}

Inference time follows a different pattern. The full-precision model is consistently the fastest treatment, while quantized models generally show additional latency. Among the quantization techniques, GPTQ provides the best trade-off, requiring slightly more memory than AWQ (approximately 1,000\,MiB on average) but performing inference significantly faster. AWQ, in contrast, exhibits longer inference times across datasets. AQLM shows the slowest execution overall, frequently generating excessively long outputs, which aligns with its poor efficacy results reported in RQ1. Therefore, we argue that the memory gains are not worth the degraded performance of efficacy (RQ1) and inference time.

From a practical perspective, the observed inference time remain relatively small for all datasets (all below 3 minutes when excluding AQLM) such that the primary benefit of quantization lies in reducing memory requirements rather than improving execution speed.

\begin{coloredbox}{colorrq}{colorrq!20}
\noindent \textbf{Answer to RQ2:} Quantization significantly reduces GPU memory consumption, lowering VRAM usage by more than half compared to the full-precision model. This improvement comes with an increase in inference time, particularly for AWQ and AQLM. Overall, GPTQ provides the most favorable balance between memory reduction and execution speed, making it the most practical quantization strategy among the evaluated approaches.
\end{coloredbox}

\subsection{RQ3 – Scaling with Artifact Size}

\begin{figure}
    \centering
    \includegraphics[width=\linewidth]{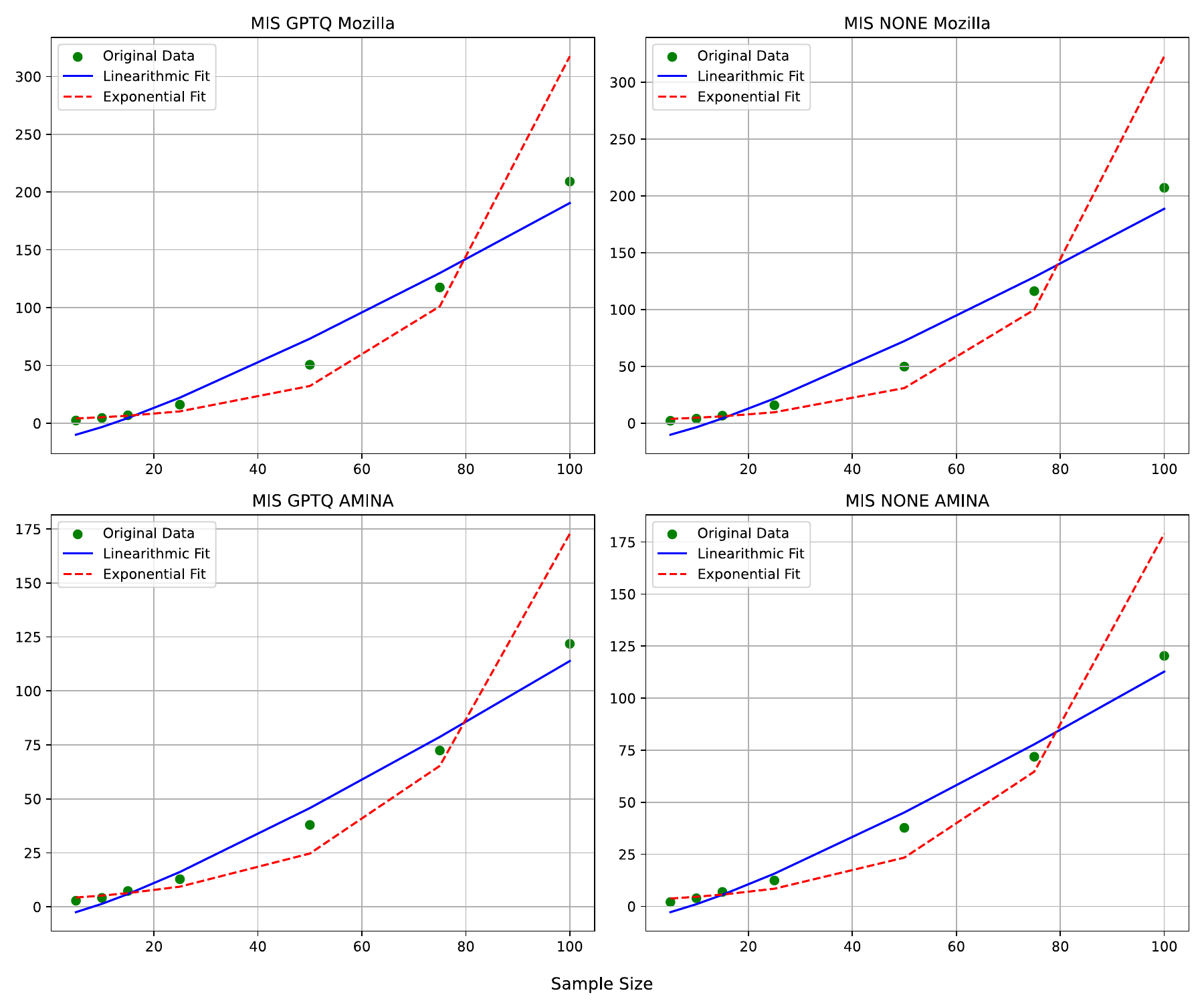}
    \caption{Linear regression showing inference time as artifact size increases.}
    \label{fig:rq3-scaling}
\end{figure}

To examine how input size affects RT trace generation, we gradually increase the subset size of requirements up to 100 per run. Since this experiment requires progressively larger artifact sets, we limit the analysis to the two largest datasets (AMINA and Mozilla) and the best performing quantization (GPTQ). Figure~\ref{fig:rq3-scaling} shows a linear regression with two distributions (Linearithmic and Exponential) of how inference time evolves as the number of requirements increase.

Contrary to an assumption of linear growth, inference time follows a linearithmic trend ($n \log n$). A regression analysis confirms a strong fit for this model for both GPTQ and the full-precision model, with $R^2$ values of approximately $0.96$ for Mozilla and $0.98$ for AMINA. Importantly, both models exhibit nearly identical scaling behavior, indicating that quantization does not significantly alter how inference time grows with artifact size. This suggests that while quantization reduces memory requirements (RQ2), the computational cost of processing larger inputs remains largely determined by the artifact size itself.

\begin{figure}
    \centering
    \includegraphics[width=\linewidth]{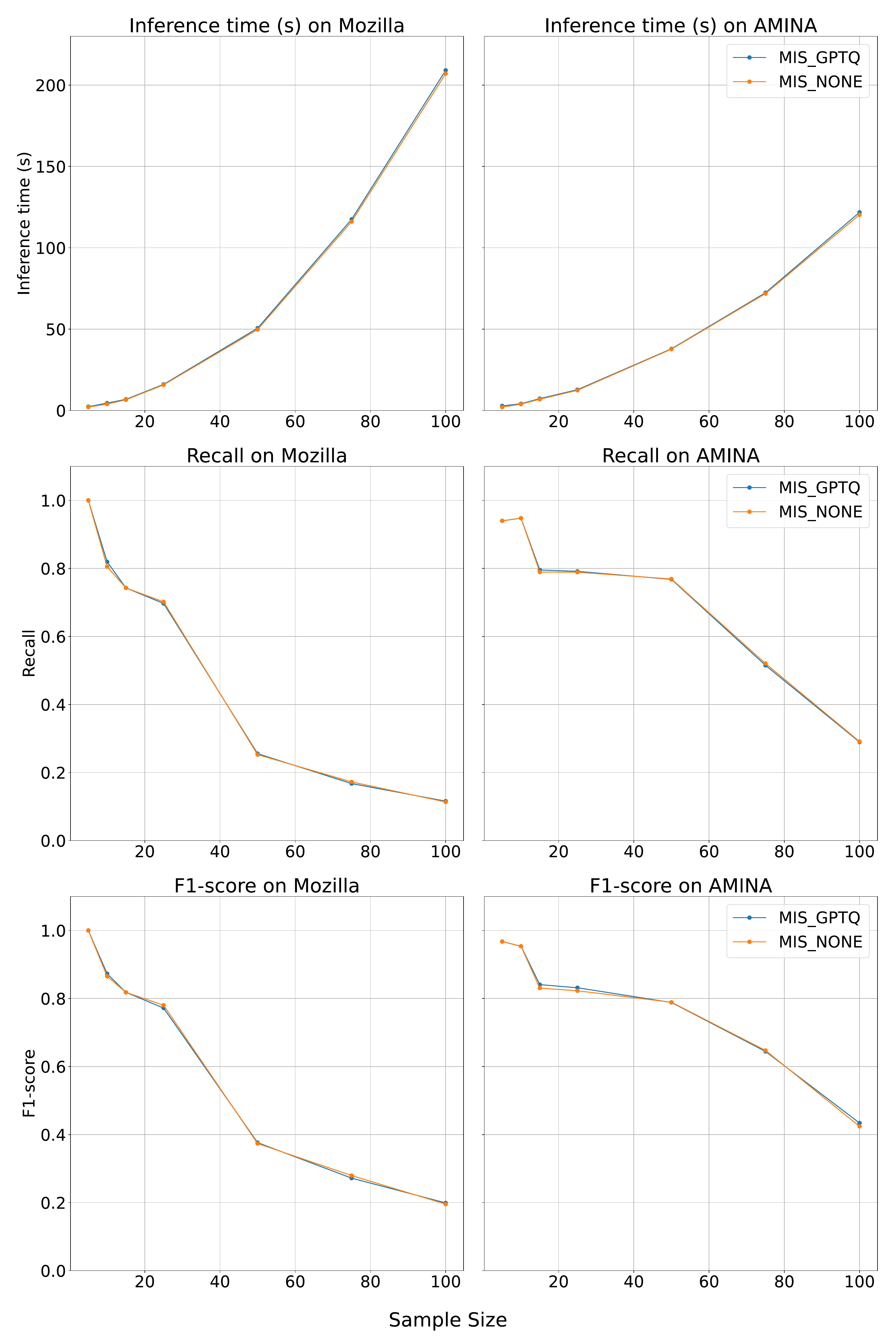}
    \caption{Inference time and selected efficacy metrics as dataset subset size increases.}
    \label{fig:RQ3_charts}
\end{figure}

Figure~\ref{fig:RQ3_charts} illustrates how efficacy metrics evolve as the subset size increases. Balanced accuracy remains relatively stable, but recall and $F_1$-score degrade noticeably for larger inputs. This indicates that as more artifacts are introduced, models tend to miss an increasing number of true trace links, due to the growing number of candidate requirement–test pairs that must be evaluated.

Despite these changes, GPTQ remains closely aligned with the full-precision model across all subset sizes, i.e., both lines overlap in Figure~\ref{fig:rq3-scaling}. Note that a identifying a specific trend requires the full scaling data, which we explore in future work. Nonetheless, the observations from the analyzed scaling reinforce the findings from RQ1 and suggests that quantization preserves efficacy even when the number of artifacts increases.

\begin{coloredbox}{colorrq}{colorrq!20}
\noindent \textbf{Answer to RQ3:} As artifact sets grow, inference time increases following a linearithmic trend rather than a linear one, while efficacy metrics remain largely stable except for declines in recall and $F_1$-score. Quantization does not significantly change this scaling behavior. Consequently, artifact size has a stronger impact on latency and recall than the choice between quantized and full-precision models.
\end{coloredbox}
\section{Discussion and Implications}

\subsection{Trade-offs of Using Quantized LLMs for REST}

Our results confirm that quantization substantially reduces hardware requirements for automated RT alignment. Both GPTQ and AWQ reduce VRAM usage by more than half compared to the full-precision Mistral model, while maintaining comparable efficacy. This result extends earlier findings by Leon-Quinstedt et al.~\cite{quinstedt2024Optimizing}, which showed that smaller LLMs can perform comparably to larger ones. Our study demonstrates that this observation also holds when model compression techniques such as quantization are applied. 

Note that the slight advantage of quantized models over full precision can be explained by stochastic noise. Differences shown in Table~\ref{tab:results-all} are mostly below 0.05 with standard deviations around 0.1. In the Mozilla dataset, where Table~\ref{tab:rq1-posthoc} reports statistically significant results favoring the full-precision model, most pairwise comparisons were not significant and were omitted from the table.

\begin{coloredbox}{color-imp}{color-imp!20}
\noindent \textbf{Implication:} In practice, our findings indicate that RT alignment pipelines based on LLMs can be deployed on a wider range of hardware, including consumer-grade GPUs.
\end{coloredbox}

However, the results also reveal important trade-offs. Contrary to common expectations in the quantization literature, the quantized models did not consistently achieve faster inference times. Instead, the full-precision model often remained the fastest configuration. We noticed that some quantized inference pipelines introduce runtime overhead, for example when intermediate computations require temporary dequantization. Similar observations have been reported in literature where 4-bit quantization led to retained performance but increased inference time~\cite{jin2024comprehensive}. Nevertheless, the observed latency differences remain small in practice, as all viable model configurations completed inference within a few minutes.

Among the evaluated methods, GPTQ offers the most favorable balance between efficiency and efficacy. GPTQ consistently preserved the traceability performance of the full-precision model while significantly reducing memory requirements. AWQ also maintained comparable efficacy, although with somewhat slower inference times. In contrast, AQLM performed poorly across all efficacy metrics, largely due to the extreme compression introduced by its 2-bit quantization. This suggests that while moderate quantization can preserve model behavior, overly aggressive compression may remove too much information for tasks such as RT alignment.

Our findings also reinforce scalability concerns reported in earlier work on automated traceability~\cite{ivarsson2023automated}. Consistent with those observations, our RQ3 analysis shows that inference time increases with artifact size following a linearithmic trend. While quantization reduces memory consumption, it does not fundamentally change this scaling behavior. As artifact sets grow, recall and $F_1$-score decline, suggesting that models struggle to identify true trace links when the number of candidate requirement–test pairs increases.

\begin{coloredbox}{color-imp}{color-imp!20}
\noindent \textbf{Implication:} Improving the scalability of LLM-based RT alignment may require managing artifact size rather than relying solely on model optimization. Techniques such as artifact clustering, candidate filtering, or hierarchical trace generation could help reduce the search space of possible links.
\end{coloredbox}

\subsection{Challenges in Adopting Quantized LLMs}

While quantization lowers hardware requirements, deploying LLMs for RT alignment still presents practical challenges. The LLM ecosystem evolves rapidly, with frequent updates to models, libraries, and dependencies. Environment configuration also proved non-trivial in our experiment. Each quantized model often required a separate runtime setup, including dedicated Docker containers and GPU configurations. For example, configuring AQLM required extensive debugging of environment dependencies, yet ultimately produced unusable outputs for RT alignment.

Hardware compatibility further complicates deployment. Many development environments rely on non-Nvidia hardware, such as Apple's M-series chips, which can be incompatible with the CUDA-based tooling commonly used for LLM inference. Even on high-performance clusters, we observed that quantization alone may not sufficiently reduce the resource requirements of larger models, particularly when processing larger artifact sets.

Another key factor is artifact quality and dataset characteristics. Prior traceability studies emphasize that the quality and structure of requirements and tests strongly influence automated link generation~\cite{bjarnason2014Challenges}. In our study, the AMINA dataset originates from a regulated energy organization and contains relatively structured and well-defined artifacts, which likely contributes to the strong performance observed across models. In contrast, less structured datasets may introduce ambiguity that complicates link generation. This reinforces the observation that the effectiveness of LLM-based RT alignment depends not only on model selection but also on the quality of the underlying artifacts.

Finally, artifact size plays an important role in the practical feasibility of LLM-based RT alignment. Our initial experiments attempted to process subsets of up to 100 requirements, but this proved computationally expensive for several models. Our future work aim to investigate trace generation on artifacts that have changed between code revisions. In practice, many existing trace links remain stable, meaning that recomputing links for the entire artifact set may be unnecessary. 

\begin{coloredbox}{color-imp}{color-imp!20}
\textbf{Implication.} Incremental strategies that prioritize modified artifacts may help keep computational costs practical, particularly when organizations maintain high-quality and well-structured requirements (such as those observed in the AMINA dataset), stable execution environments, and manageable artifact subsets.
\end{coloredbox}

\subsection{When to Use LLMs or Lightweight Similarity Methods}

Not all RT alignment scenarios require the use of LLMs. Lightweight lexical similarity techniques, such as Jaccard or Cosine Similarity, can provide a practical alternative when requirements and test cases share substantial textual overlap. However, these techniques rely on exact or near-exact word matches and therefore cannot capture semantic relationships between artifacts. Consequently, their effectiveness strongly depends on the structure and vocabulary consistency of the underlying requirements and test specifications~\cite{khojah2023evaluating}.

We outline the following practical considerations that can help practitioners decide whether LLM-based methods are necessary. First, examine the textual characteristics of the artifacts: if requirements and tests consistently reuse the same terminology and phrasing, lexical similarity methods may be sufficient. Second, when ground truth trace links are available, a lightweight baseline such as Cosine Similarity can be quickly evaluated to assess whether acceptable performance can be achieved with minimal computational cost. Third, if artifacts contain implicit relationships, or domain-specific language, LLMs are more suitable because they can capture semantic similarity beyond exact word matches.

\begin{coloredbox}{color-imp}{color-imp!20}
\textbf{Implication.} Lightweight similarity methods can serve as a practical first step for RT alignment when artifacts share consistent vocabulary. When requirements and tests exhibit more varied phrasing or implicit relationships, LLM-based approaches become more suitable despite their higher computational cost.
\end{coloredbox}

\subsection{Threats to Validity and Limitations}

Regarding \textbf{internal validity}, the stochastic nature of LLMs means that the same prompt can generate different outputs. To mitigate this effect, we execute prompts multiple times under consistent hyperparameter settings. Our study also focuses on a limited set of open-weight models that represent common practitioner choices and align with prior work~\cite{quinstedt2024Optimizing}. While this enables direct comparison with existing studies, other models and configurations may yield different results. In addition, we rely on quantized models distributed through the HuggingFace platform. Although these models follow recommended quantization procedures, performance may vary depending on implementation details such as bit-width configuration or preprocessing steps. Finally, we evaluate each quantization technique using a single target bit-width configuration. Exploring additional quantization levels could provide a more comprehensive understanding of how aggressive compression affects RT alignment performance.

Regarding \textbf{external validity}, our evaluation focuses specifically on RT alignment tasks. While the findings provide insights into the trade-offs of quantized LLMs in this context, the results may not generalize directly to other software engineering tasks or domains. Moreover, our experiments focus on a single open-weight model, Mistral-7B. This choice was deliberate, as we prioritized a focused and controlled evaluation of quantization effects over a broader comparison across several model families. Nevertheless, the use of a single model may limit the generalizability of the results, since other models may behave differently under quantization. Evaluating additional model families, such as Llama or Qwen, is therefore an important direction for future work.

Regarding \textbf{construct validity}, several design choices may influence the measurements. The ground truth trace links used in our datasets originate from industrial practitioners and prior academic studies. Although these mappings reflect accepted standards, they may still contain inaccuracies. Additionally, the prompt template used in our experiment is derived from prior work that evaluated multiple prompt configurations~\cite{quinstedt2024Optimizing}. While this strengthens comparability with earlier studies, alternative prompts could influence model performance. Finally, our measurements of inference time and GPU memory rely on established profiling tools, including Python’s \texttt{perf\_counter} and \texttt{nvidia-smi}. These tools introduce minimal overhead, and repeated runs with model reloading were used to reduce the impact of caching or system-level effects.
\section{Conclusion and Future Work}

In this paper, we investigate whether quantized LLMs enable a cost-effective generation of RT trace links. Quantization techniques such as GPTQ and AWQ reduce the numerical precision of model parameters, significantly lowering memory requirements while preserving most of the model’s predictive capability~\cite{frantar2023GPTQ,lin2024AWQ}. Our results show that these quantized models can maintain comparable efficacy to a full-precision (i.e., non-quantized) model when generating RT trace links while reducing GPU memory consumption by more than half. These findings suggest that quantization can make LLM-based traceability more feasible for practical deployment, particularly in maintenance scenarios where trace links must be continuously updated as artifacts evolve.

At the same time, our study highlights several practical considerations. While quantization substantially reduces memory usage, it does not necessarily improve inference time, and artifact size and quality remain a key factor affecting scalability. As the number of requirements and tests increases, inference time grows and recall may degrade due to the expanding number of candidate trace pairs. These results reinforce previous observations that scaling automated traceability remains challenging when artifact sets become large~\cite{ivarsson2023automated}. Consequently, artifact management strategies, such as filtering, categorization, or incremental trace updates, may be necessary to ensure that LLM-based trace generation remains practical in large-scale systems.

Our future research cover a variety of directions. First, we aim to evaluate multiple quantization techniques in an ablation study, examining how different target bit-width configurations could provide deeper insights into how compression levels affect trace generation quality and computational efficiency. Moreover, we aim to investigate the scalability of these approaches in larger industrial contexts with thousands of artifacts. One of the main hindrances is to get access to large-scale RT datasets, which are often proprietary and not publicly available. However, we plan to explore collaborations with industry partners to access such data and evaluate the performance of quantized LLMs in real-world settings.

Finally, emerging trends in agentic AI and retrieval-augmented generation (RAG) present new opportunities for integrating traceability support directly into development workflows. Modern IDE-integrated agents are increasingly capable of reasoning over project artifacts and maintaining contextual knowledge during development. In such environments, quantized LLMs could enable lightweight traceability agents that continuously maintain RT trace links as artifacts evolve, rather than requiring expensive offline recomputation. Exploring such integrations represents a promising direction for future work at the intersection of software traceability, AI-assisted development tools, and software maintenance research.

\section*{Acknowledgements}
We are grateful to our industry partners for sharing the dataset used in our experiment. LLM executions were enabled by resources provided by the National Academic Infrastructure for Supercomputing in Sweden (NAISS), partially funded by the Swedish Research Council. This work was also supported by the Lars Pareto Grant from the University of Gothenburg.

\bibliographystyle{IEEEtran}
\bibliography{lib}

\end{document}